\documentclass[reprint,superscriptaddress,amsmath,amssymb,aps,prd,floatfix,nofootinbib]{revtex4-2}
\pdfoutput=1

\usepackage{amsmath,amssymb,graphicx}
\usepackage{hyperref}
\usepackage{xcolor}

\usepackage{booktabs}
\usepackage{makecell}
\usepackage{enumitem}

\begin{document}

\title{An AI-based Detector Simulation and Reconstruction\\ Model for the CLAS12 Detector at JLab}

\author{Tyler Hellstern}
\email{tyler.hellstern@duke.edu}
\affiliation{Department of Physics, Duke University, Durham, NC 27708, USA}

\author{Benjamin Nachman}
\email{nachman@stanford.edu}
\affiliation{Department of Particle Physics and Astrophysics, Stanford University, Stanford, CA 94305, USA}
\affiliation{Fundamental Physics Directorate, SLAC National Accelerator Laboratory, Menlo Park, CA 94025, USA}

\author{Anselm Vossen}
\email{anselm.vossen@duke.edu}
\affiliation{Department of Physics, Duke University, Durham, NC 27708, USA}

\author{Dmitrii Kobylianskii}
\affiliation{Weizmann Institute of Science, Rehovot, Israel}

\date{\today}

\begin{abstract}
Detector simulations serve a critical role in Nuclear and Particle Physics for design and analysis, but these expensive simulation programs also act as computational bottlenecks. This work extends the Parnassus framework methods to provide an end-to-end generative AI based fast simulation for the CLAS12 detector at Jefferson Lab. By using Continuous Normalizing Flows with Conditional Flow Matching, this model replicates the full simulation with high fidelity at speeds orders of magnitude faster. This approach naturally handles complex detector responses that depend on the full initial and final state by mapping the generator-level events directly to reconstruction-level events in a set-to-set generation approach. As this work demonstrates, the Parnassus framework provides a flexible and accurate tool that aims to alleviate the current computation bottleneck and enable new simulation based techniques for analysis and design.
\end{abstract}

\maketitle

% Main text
\section{Introduction}\label{sec:intro}

Simulations are critical for research in relativistic nuclear physics.  Complex detectors measure multi-particle final states and simulations are required to connect the underlying physical models to observable quantities.  CLAS12 at Jefferson National Laboratory is one such nuclear physics detector, used for exploring the internal structure and dynamics of nucleons and nuclei.  For CLAS12 and similar experiments, the simulation of the detector and reconstruction of outgoing particles presents a severe computational challenge~\cite{CLAS12_reconstruction,CLAS12_Sim}.  This is especially acute for AI-based inference, where a large ensemble of simulations are required for optimization and uncertainty quantification~\cite{Cranmer:2019eaq, singh2026directbayesianinferencehelicity}.

The solution to this challenge is to complement a full, detailed simulation and reconstruction workflow with a fast, surrogate model.  Previous approaches such as FASTMC~\cite{2020EPJWC.24101011L}  to build such a tool through parameterized smearing functions have not been widely adopted at CLAS12 in part because they are hand crafted and fundamentally limited in accuracy.  AI can solve all of these challenges. Its flexibility and automated fitting leads to enhanced accuracy~\cite{Paganini:2017hrr,Paganini:2017dwg,Krause:2024avx,Hashemi:2023rgo,Butter:2022rso,Adelmann:2022ozp,Feickert:2021ajf,Krause:2026ayh}.  Recently, there has been a proposal to accelerate parts of the CLAS12 simulation with AI~\cite{Granger:2026vfd}, but this only replaces a portion of the expensive detector simulation pipeline and none of the reconstruction chain.

Particle-flow Neural Assisted Simulations (Parnassus) provides a framework to combine speed and accuracy~\cite{Kobylianskii:2024sup,Dreyer:2024bhs,Dreyer:2025zhp,Elabd:2026qfw}.  By mapping generator-level particles to reconstructed objects, Parnassus is a surrogate for both simulation and reconstruction.  The full framework has both parametric and deep generative model paths, trading off accuracy, speed, and interpretability. Prior work has demonstrated and validated this method for
the CMS~\cite{Dreyer:2024bhs,Elabd:2026poc} and ATLAS~\cite{ATLAS:2026parnassus} detectors at the LHC, the ALEPH detector at LEP~\cite{Lo:2026aleph}, the CLD detector concept for the FCC \cite{qureshi2026parnassusclddetectorgenerative}, and the SLD detector at SLAC~\cite{Lo:2026vbs}.

In this paper, we utilize the deep generative model path of Parnassus to provide a highly accurate surrogate model for the CLAS12 simulation and reconstruction chain. This represents a new step for Parnassus into the world of medium energy, stationary target, high precision experiments. The ultimate goal of the Parnassus framework remains the same: to alleviate the computational bottleneck of detector simulations and enable the development of new simulation based techniques for analysis and design that would otherwise be inaccessible.  

This paper is organized as follows. Section \ref{sec:methods} describes the details of the Parnassus model training, including a brief description of the architecture, an overview of the simulation data set used for training, and a discussion of the CLAS12 specific modifications made for the training and evaluation pipelines. Section \ref{sec:results} will present the results and demonstrate the usefulness of this Fast Simulation for CLAS12-specific research. Section \ref{sec:conclusion} will conclude with an argument of how this demonstrates the power and flexibility of the Parnassus ML based approach to fast simulations.

\subsection{CLAS12 Spectrometer}\label{sec:intro_clas12}
\begin{figure}
    \centering
    \includegraphics[width=0.95\linewidth]{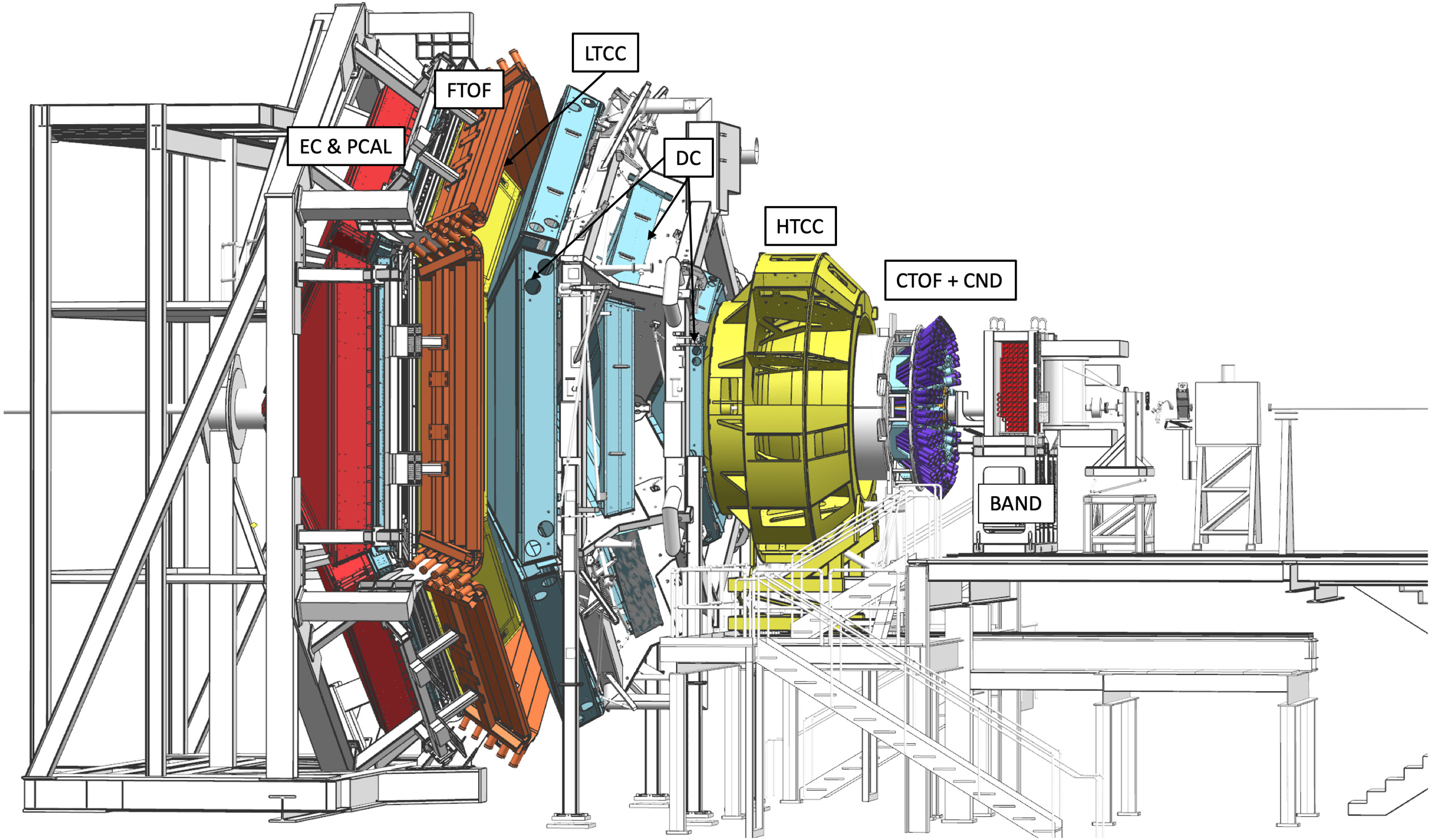}
    \caption{The CEBAF Large Acceptance Spectrometer (CLAS12) at Thomas Jefferson National Lab is part of a stationary target experiment with a polarized electron beam. The Forward Detector (FD) covers the polar angle region of $5^\circ < \theta < 35^\circ$ and consists of the calorimeters (EC \& PCAL), the Forward Time Of Flight (FTOF), the Low Threshold Cherenkov Counter (LTCC), and the Drift Chambers (DC). Image credit: \cite{CLAS12_spectrometer_NIM}}
    \label{fig:clas12}
\end{figure}

\begin{figure*}
    \centering
    \includegraphics[width=0.95\textwidth]{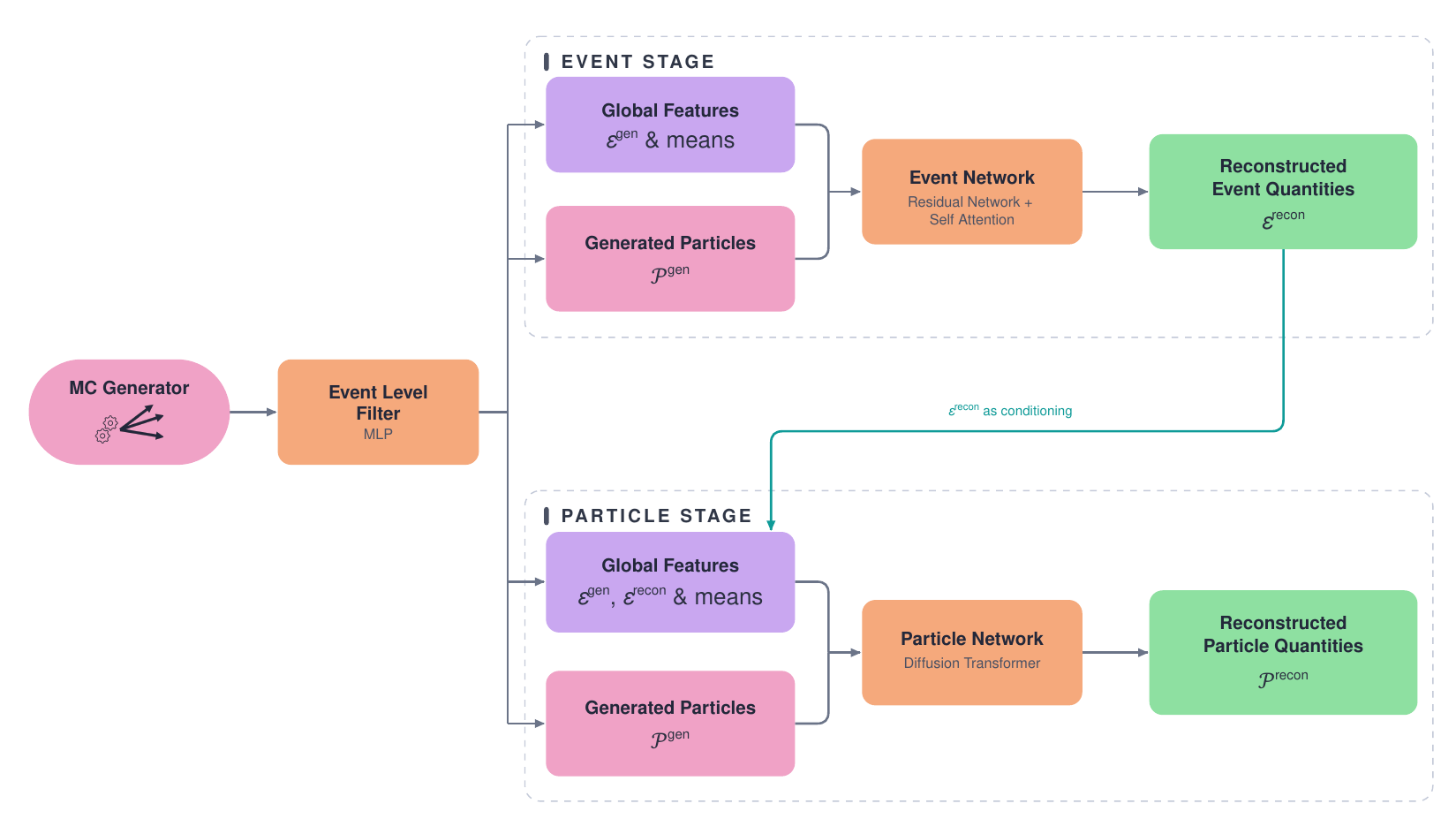}
    \caption{High level overview of the Parnassus Architecture during evaluation. The event and particle level quantities used for conditioning are $\varepsilon=(N,N_g,N_n,\sum p,H_x,H_y)$ and $\mathcal{P} = (p, \theta, \phi, \beta, \mathbf{v}, PID)$. The Event and Particle network are trained independently, but the particle network relies on the event network to produce the reconstructed event level quantities during evaluation. The MLP filter is trained to filter out events with no reconstructed scattered electron.}
    \label{fig:architecture}
\end{figure*}

The CEBAF Large Acceptance Spetrometer (CLAS12) at Thomas Jefferson National Labs is designed for high precision measurements of electron-nucleon collisions. The Continuous Electron Beam Accelerator Facility (CEBAF) provides CLAS12 with a polarized electron beam at medium energy scales around 10 GeV incident on a stationary target. A variety of experiments (or Run Groups) with different physics motivations use the CLAS12 detector at different times, but the primary goal of CLAS12 is to map the 3D substructure of nucleons. It follows in a legacy of experiments at SLAC, HERA, and COMPASS, while specializing in precise particle identification across a large acceptance \cite{DIEHL2023104069}. 
ma
For simulations, CLAS12 uses a C++ modelling framework called GEMC, which relies on Geant4 for simulating the passage of particles through detector materials and sensitive regions. The digitization and electronics are approximated separately for each subdetector and are described in detail in Ref \cite{CLAS12_Sim}. The simulated detector response from GEMC is then passed to the reconstruction software, which is common between synthetic and experimental data.

The CLAS12 reconstruction chain utilizes drift chambers and magnetic fields for particle momentum, electromagnetic calorimeters for electron, photon, and neutron energy and particle identification (PID), cherenkov and time of flight detectors for PID and timing information, and vertex trackers for additional trajectory reconstruction. The event builder first reconstructs particle tracks through the drift chambers and hits in the calorimeters independently. Then it matches the hits and tracks based on position and timing information. Once hits and tracks have been matched (unmatched hits are considered neutral particles), particle species are identified and the event start time is determined. Then the event builder performs a second tracking iteration based on the timing information and finishes with a second pass over the reconstructed particles\cite{CLAS12_reconstruction}. In this way, CLAS12 leverages timing information from the High Threshold Cherenkov Counter (HTCC) and Time of Flight Detectors (FTOF and CTOF). The HTCC is tuned to provide separation between electrons and pions, while the FTOF and/or CTOF separate pions, kaons, and protons. The initial start time of the interaction is calibrated preferentially through the reconstructed scattered electron. This means that particle identification of hadrons suffers considerably if the scattered $e^-$ is not found. These specialized subdetectors provide CLAS12 with precise Particle Identification across its large acceptance \cite{CLAS12_reconstruction}.

Previous work with Parnassus has been focused on High Energy Particle Physics contexts. Now Parnassus is being employed in the context of a medium energy, precision experiment. At CLAS12, a finer particle identification is required (PDG-ID vs class ID) and special importance is placed on accurately reconstructing the scattered electron from the interaction. These differences informed how Parnassus was trained for CLAS12. 

\section{Methods} \label{sec:methods}

\begin{table*}[!t]
    \centering
    \caption{A list of modifications made to CLAS12 compared to the CMS Parnassus model \cite{Dreyer:2025zhp}}
    \small
    \label{tab:CLAS12mods}
    \begin{tabular}{lcc}
        \toprule
        \textbf{Modification} & \textbf{CMS Parnassus} & \textbf{CLAS12 Parnassus} \\
        \midrule
        Event Observables: & $\varepsilon=(N,H_T,E_x^{miss},E_y^{miss})$ & $\varepsilon=(N,N_g,N_n,\sum p, H_x, H_y)$ \\
        Particle Observables: & $\mathcal{P}=(p_T,\eta,\phi,\mathbf{v}, class) $ & $\mathcal{P}=(p,\theta,\phi,\beta, \mathbf{v},PID)$\\
        \# Training Events: & 2.8M & 40M \\
        \# Trainable Params (Event/Particle): & 470,532/4,864,427 & 2,246,662/8,634,644\\
        Particle ID: & Class ID (5 categories) & PdgID (12 categories) \\ 
        Event Network Architecture: & Residual Network & Residual Network + Self-Attention \\
        \textbf{Pre-Filter:}& \textbf{None} & \textbf{Filter events with no reconstructed $e^-$} \\

        \bottomrule
    \end{tabular}
\end{table*}

Parnassus makes predictions in two stages. The first stage is the Event Network, which predicts the event-level quantities.  These reconstructed event level variables $\varepsilon^{recon}$ are then passed to the Particle Network during evaluation for better prediction of the particle-level quantities of interest $\mathcal{P} = (p, \theta, \phi, \beta, \mathbf{v}, PID)$. Here, $p$, $\theta$, $\phi$, $\beta$, and $\mathbf{v}$ are the momentum, polar angle, azimuthal angle, speed relative to the speed of light, and vertex vector of the particles. $PID$ is the one-hot encoded PDG Particle Identification Code. These stages are trained independently, but the Particle Network depends on the Event Network during inference. During training, the full reconstructed event level quantities are used as additional inputs for the Particle Network. As shown in Fig~\ref{fig:architecture}, these networks are conditioned on generated global features and generated particle level features. All of these features are scaled to a common scale based on the particle's PID in order to avoid biasing the model's preference of variables. The mean values used to scale the features are passed to the model as global features. See Ref \cite{Dreyer:2025zhp} for more details on the architecture.

The chosen event-level quantities are $\varepsilon=(N,N_g,N_n,\sum p,H_x,H_y)$, where $N$ is the event multiplicity, $N_g$ and $N_n$ are the number of photons and neutrons respectively, $\sum p$ is the total sum of momentum of all particles in the event, and $H_x$ and $H_y$ are the x and y components of the hadronic momentum (the momentum of all particles in the event except the scattered electron). These variables were specifically chosen for the CLAS12 context. The $N_g$ and $N_n$ variables improved the event network multiplicity prediction, as well as the particle network's final PID prediction. This is likely due to a known reconstruction challenge where false clusters in the calorimeter can produce large influxes of false neutrals in the final reconstructed events \cite{matousek2025aiassistedobjectcondensationclustering}. $H_x$ and $H_y$ add global information about the azimuthal distribution of reconstructed particles in the event. Because of the large acceptance of CLAS12, the inclusion of the scattered electron momentum often cancels the contributions from the hadronic content of the event, but the exclusion of the scattered electron improved the performance of the model. 

Parnassus is based on Continuous Normalizing Flows (CNFs)
\cite{chen2019neuralordinarydifferentialequations}, which generate samples
by integrating a learned time-dependent vector field,
$\mathrm{d}x/\mathrm{d}t = v_\theta(t,x)$.
The vector field is trained using Conditional Flow Matching (CFM)
\cite{lipman2022flow}, with a linear interpolation between data
$x \sim p_{\mathrm{data}}$ and Gaussian noise
$\varepsilon \sim \mathcal{N}(0,I)$:
\begin{equation}
    x_t = (1-t)x + t\varepsilon,
    \qquad u_t = \varepsilon - x,
    \label{eq:prob_path}
\end{equation}
where $t \sim \mathcal{U}(0,1)$ and $u_t$ is the target velocity.
The model is trained to predict this velocity by minimizing
\begin{equation}
    \mathcal{L}_{\mathrm{CFM}}(\theta)
    = \mathbb{E}_{t,x,\varepsilon}
    \left[
        \left\|v_\theta(t,x_t)-u_t\right\|^2
    \right].
\end{equation}
Samples are generated by integrating the learned vector field
from $t=1$ (noise) to $t=0$ (data).
Further implementation details and hyperparameter choices follow
Ref.~\cite{Dreyer:2025zhp}.

The Event Level Filter block in Fig~\ref{fig:architecture} is a new addition for the CLAS12 implementation of Parnassus. This MLP binary classifier is trained to identify events where the scattered electron in the DIS interaction is reconstructed. For this CLAS12 montecarlo dataset, $81\%$ of the generated scattered electrons were not reconstructed by the detector. In data this rate is lower because the events are pre-filtered by the electron trigger, but in simulation this leads to an inefficient use of resources to reconstruct events that will not be analyzed. Furthermore, the reconstructed electron is preferentially used to establish the event start time by the reconstruction software, which is important for particle identification. By cutting out these events where the particle identification is considerably less reliable, we simplify the reconstruction mapping that Parnassus needs to learn. 

To match the finer PID reconstruction at CLAS12, the Class ID from the CMS version of Parnassus was swapped with a finer PdgID to match CLAS12's finer particle identification ability. This required an increase in the parameter count for the particle network to improve PID prediction. In addition, to improve the Event Network's ability to predict the multiplicity, a single layer DiT self-attention block was added to compute the self-attention of the input truth-level particles. This change, in addition to the choices made for the global feature variables, served to provide a highly accurate prediction of the event multiplicity. This event multiplicity variable had the highest impact on the performance of the particle network because it directly determines the size of the set of initialized particles during inference. In the context of CLAS12, where the multiplicity is on average less than 10, the impact of a small error in the multiplicity prediction is much higher than in the context of High Energy Physics where the multiplicity is on the order of hundreds. 

Table \ref{tab:CLAS12mods} lists all of the major changes made to Parnassus for the CLAS12 context.

\subsection{Dataset and Training}\label{sec:methods_data}
The training and test datasets came from the pre-processed Monte Carlo dataset used for the Run Group A experiment with an unpolarized Hydrogen target (See Appendix~\ref{app:A} for more details). The generator used for this dataset is the clasdis generator \cite{clasdis_generator}, which models Deep Inelastic Scattering (DIS) and is tuned specifically for the CLAS12 kinematics. This generator provides a wide range of examples of reconstruction for Parnassus to learn from, but does not limit the model to only being used for DIS event reconstruction. As shown in previous work \cite{Dreyer:2025zhp}, Parnassus factorizes the generator level physics from the reconstruction level detector response. This implies that the model will faithfully impose the detector response on other types of physic generators as well. 

The specific detector response that Parnassus reproduces depends on the particle level cuts imposed on the dataset. For this dataset, there are a set of standardized fiducial and PID refinement cuts that are made on variables like calorimeter sampling fraction and hit location \cite{avakian_clas12_nodate,diehl_fiducial_nodate}. These cuts were made on the training dataset to ensure that Parnassus learns the most universally applicable reconstruction chain. The details of which cuts were applied can be found in Appendix~\ref{app:A}.

In addition to these standard CLAS12 cuts, there are additional cuts imposed to reduce outliers that negatively affect training. These are also described in detail in Appendix~\ref{app:A}. Most notable of these Parnassus-specific cuts is a Forward Detector cut that removes all reconstructed particles outside of the $5^\circ< \theta <35^\circ$ region. This cut simplifies the reconstruction task for this first application of Parnassus at CLAS12. A second notable cut removes events where the electron is not reconstructed from the training set. In the test dataset, this cut is replaced by the pre-filter described in Sec~\ref{sec:methods_filter}.

\begin{figure}
    \centering
    \includegraphics[width=0.95\linewidth]{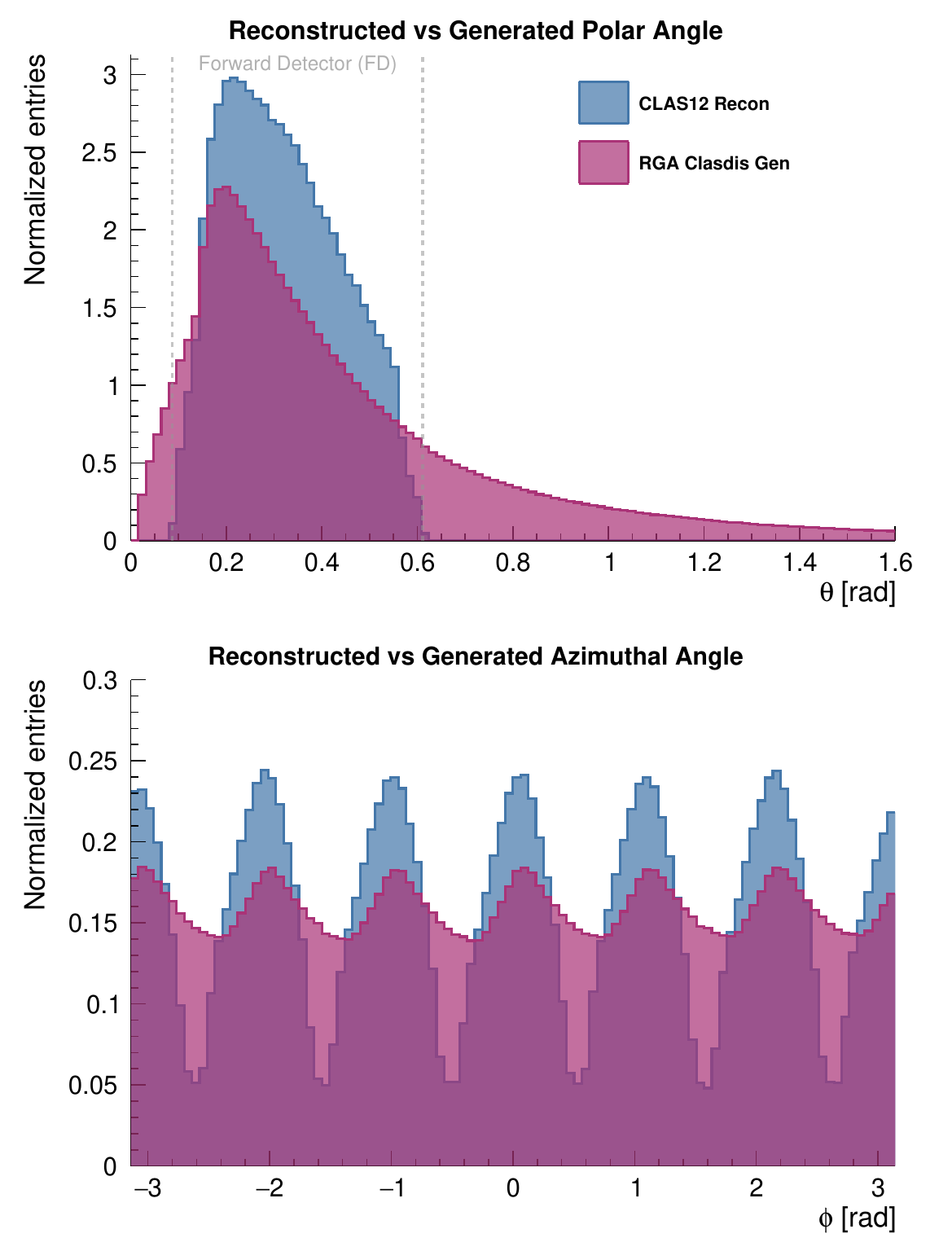}
    \caption{This figure shows the $\theta$ and $\phi$ distributions of the training data set.}
    \label{fig:train_kin}
\end{figure}

An example of the training data is shown in Fig~\ref{fig:train_kin}. Here, the scattered electron cut imposes the 6-fold shape of the detector acceptance on the generator level azimuthal angle distribution. Without this event level cut, the generated particles are flat in $\phi$. In the $\theta$ plot, only particles thrown in the forward detector acceptance are reconstructed. This effectively teaches the model to not reconstruct any particles outside this region.

Table~\ref{tab:hyperparameters} lists some relevant hyperparameters used during training. A lower multiplicity per event motivates a larger number of events in the training set and affects the batch size and learning rate scheduler (LR Scheduler). Stochastic Weight Averaging (SWA) proved beneficial for performance, especially for the Event Network multiplicity prediction.

\begin{table}
    \centering
    \caption{Parnassus Training and Evaluation Hyperparameters.}
    \small
    \label{tab:hyperparameters}
    \begin{tabular}{lcc}
        \toprule
        & \textbf{Hyperparameters}  \\
        \midrule
        Training Data Size: & 40M events \\
        LR Scheduler: & Cosine Annealing \\
        \# LR cycles: & 1 \\
        LR min/max: & $1\times10^{-6}$/$1.2\times10^{-4}$ \\ 
        Batch Size: & 800 per GPU \\
        Optimizer: & Lion \cite{chen2024symbolic} \\
        \# GPUs for training: & 40 (DDP)\\
        \# of epochs: & 110 \\
        Test Data Size: & 6M events\\
        Particle Net ODE Solver: & DPM (40 steps) \cite{dpm_ODE_solver} \\
        Event Net ODE Solver: & PNDM (25 steps) \cite{pndm_solvers} \\
        Model Weight Averaging: & SWA (last 20 epochs) \\ 

        \bottomrule
    \end{tabular}
\end{table}

\subsection{Pre-Filtering}\label{sec:methods_filter}
\begin{table}
    \centering
    \caption{MLP Filter Hyperparameter. *These parameters were tuned using Optuna \cite{optuna_2019}.}
    \small
    \label{tab:MLP_hyperparameters}
    \begin{tabular}{lcc}
        \toprule
        & \textbf{Hyperparameters}\\
        \midrule
        Total: \# of Events & 29.8M  \\
        Train/Val/Test split: & 70\%/15\%/15\%  \\
        Optimizer: & Adam   \\
        Loss: & Binary Cross Entropy  \\
        Layers: & (3,128,128,128,1)*  \\
        \# Trainable Parameters: & 66,689*  \\
        Early Stopping Criteria: & 10 epoch patience (val-loss)  \\
        Dropout Rate & 0.02*  \\
        Learning Rate & 0.002929*  \\
        Decision Criteria & Bernouli Sampling \\

        \bottomrule
    \end{tabular}
\end{table}

As mentioned previously in this section, the event level pre-filter is implemented to remove events where no scattered electron is reconstructed. This improves the efficiency of the production of valuable events by over 5 times and simplifies the target PID reconstruction. The filtering task is best suited for a ML based approach which can capture the inherently stochastic inefficiencies of the electron acceptance. Both a Multi-Layer Perceptron (MLP) and a Boosted Decision Tree (BDT) were explored, and the MLP performed slightly better at matching the detector efficiencies across all kinematic regimes. 

\begin{figure}
    \centering
    \includegraphics[width=\linewidth]{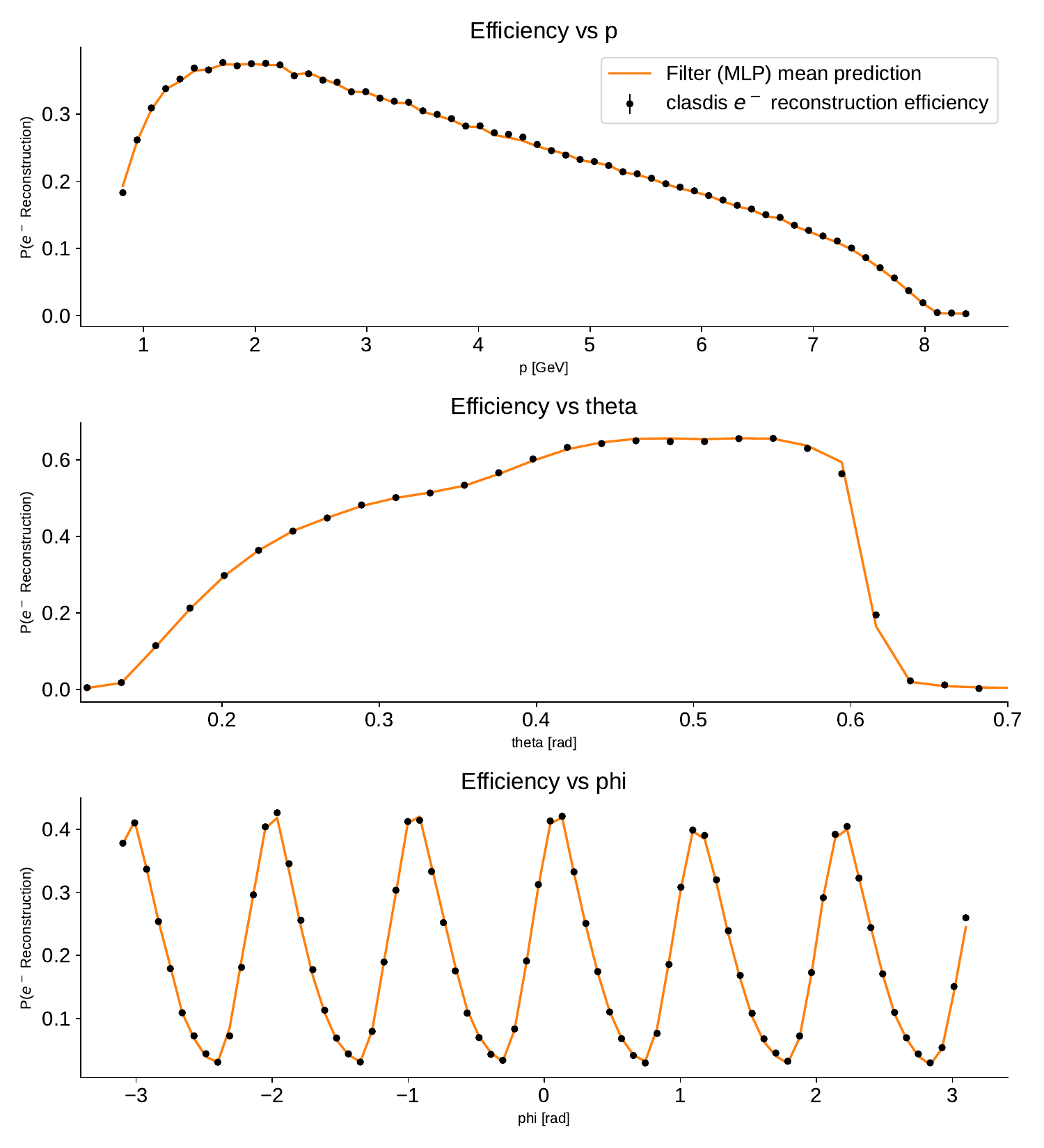}
    \caption{This figure compares the reconstructed $e^-$ efficiency of the simulated data test set with the mean probability predicted by the MLP filter.}
    \label{fig:electronEfficiencies}
\end{figure}

The pre-filter was trained on the scattered electron generator level $(p,\theta,\phi)$ kinematics, where the scattered electron is defined as the highest momentum electron in the event. The hyperparameters of this pre-filter are listed in Table~\ref{tab:MLP_hyperparameters}, and the performance of the filter is demonstrated in Fig~\ref{fig:electronEfficiencies}. Here, the average MLP output for the given kinematic bin is compared to the electron reconstruction efficiency. The filter shows good agreement across all regions of the input space, demonstrating that the model accurately predicts the probability of a given electron being reconstructed.

\section{Results}\label{sec:results}
In this section, we present the results of the fast simulation compared to the full simulation. Because this is the first full event-to-event fast simulation of it's kind for CLAS12, there are no other comparable results to show alongside. To demonstrate agreement across all aspects of the dataset, the results are broken into three sections. The first two sections are the event and particle level histograms that show the agreement of the full and fast simulation datasets on the predicted variables directly. These sections will also show the residuals (reconstructed - truth) of the corresponding quantities, which subtracts out the dependence on the truth distribution and shows the modelled detector response. The third section will show how well the fast simulation compares to the full simulation on derived variables that were not directly used during training. By looking at invariant mass distributions of $\pi^+\pi^-$ and $\pi^+\pi^0$ di-hadron pairs, we can test how well the model replicates multi-particle correlations in a useful research context. As a final comparison, these distributions will be shown next to an experimental data sample. This will demonstrate that the difference in the full simulation and the fast simulation is small compared to the difference in the full simulation and the data. This serves as a final confirmation of the usefulness and relevance of Parnassus for CLAS12.

These histograms compare the full Parnassus output to the full set of events where an electron was truly reconstructed in the full simulation. This means that the "false positive" events that the pre-filter accepted are included in the fast simulation population, and the "false negative" events that were rejected by the filter are included in the full simulation population. All results were evaluated with the Pseudo Numeric methods for Diffusion Models (PNDM) ODE Solver \cite{pndm_solvers} with 25 steps for the Event Network and Flow-DPM-Solver \cite{dpm_ODE_solver} with 40 steps for the Particle Network.

In addition to the following performance plots, the inference speed of the model was tested during evaluation. Minor modifications were made to the evaluation pipeline to improve the processing speed. More work could be done to further optimize the speed of Parnassus, so these numbers represent the current state of Parnassus for CLAS12.  The end-to-end speed of inference is 839 events/sec on a single A100 GPU with 32 CPUs and 8 data loading threads. This time measures the full evaluation chain, including the pre-filtering, data loading, generation, and output writing. The generation loop alone (excluding the data loading steps that depend on data format and loading decisions) is 1,195 events/sec, with the particle network inference taking 76\% of the full evaluation time. For comparison, the end-to-end evaluation of the full simulation on a 2019 32 core CPU node on the Jefferson Lab computing cluster is 9.6 events/sec. This was computed by running the full simulation chain on a single thread and multiplying by 32 to simulate a 32-threaded simulation job on the full CPU node. This Parnassus Fast Simulation produces output 2 orders of magnitude faster than the full simulation. In addition, this 839 events/sec does not take into account the practical boost in efficiency provided by the pre-filter. Because of the pre-filter, the fast simulation only produces events that contain a reconstructed electron. Only 19\% of the full simulation output contains events with a reconstructed electron. This means that for analysis that requires the scattered electron to be reconstructed in the event, the effective speedup over the full simulation is 460 times faster. This represents a considerable speedup of the simulation and reconstruction chain paired with a small loss in accuracy, as will be argued in the following sections. A summary of these numbers is found in Table~\ref{tab:speed}, which also includes an events/USD metric that approximates the price difference between CPU and GPU computation to provide a fairer comparison. To compute this metric, we used the per GPU price to rent an AWS instance with 8 A100 GPUs (p4d instance). We then use the per CPU core price to rent a CPU AWS instance (c5a instance) to approximate a conversion that captures the price difference in using a CPU and GPU. These prices were \$2.74 per hour for 1 GPU and \$1.23 per hour for 32 CPU cores.

\begin{table}
    \centering
    \caption{Fast Simulation speed compared to Full Simulation. The fast simulation is evaluated on a single  NVIDIA A100-SXMe-80GB GPU, while the full simulation is evaluated on a 2019 32-core xCPU node on the Jefferson Lab computing cluster (running all 32 threads in parallel).}
    \small
    \label{tab:speed}
    \begin{tabular}{lcc}
        \toprule
        & \textbf{Speed (evts/sec)} & \textbf{Cost (evts/USD)}\\
        \midrule
        Full Sim: & 9.6 & $2.8\times10^4$ \\
        Fast Sim: & 839  & $1.1\times10^6$ \\
        \bottomrule
    \end{tabular}
\end{table}

\subsection{Event Level Performance} \label{sec:results_event}

The following histograms show the event level performance of the Parnassus Fast simulation (red histogram) compared to the CLAS12 Full Simulation (filled histogram). Each event level quantity is computed from the particle level results output by the simulation. The output of the Event Network is not shown. In these histograms, $H_x$ and $H_y$ are the x and y components of the sum of momentum of all the particles except the scattered electron. $\sum p$ is the total sum of momentum of all particles in the event. $Q^2,x_B,W$ and $y$ are the momentum transfer between the electron and nucleon, the longitudinal momentum fraction of the struck parton, the invariant mass of the hadronic system, and inelasticity of the interaction respectively. The DIS variable residuals are represented as relative residuals to better show the full peak of each distribution.

\begin{figure}
    \centering
    \includegraphics[width=\linewidth]{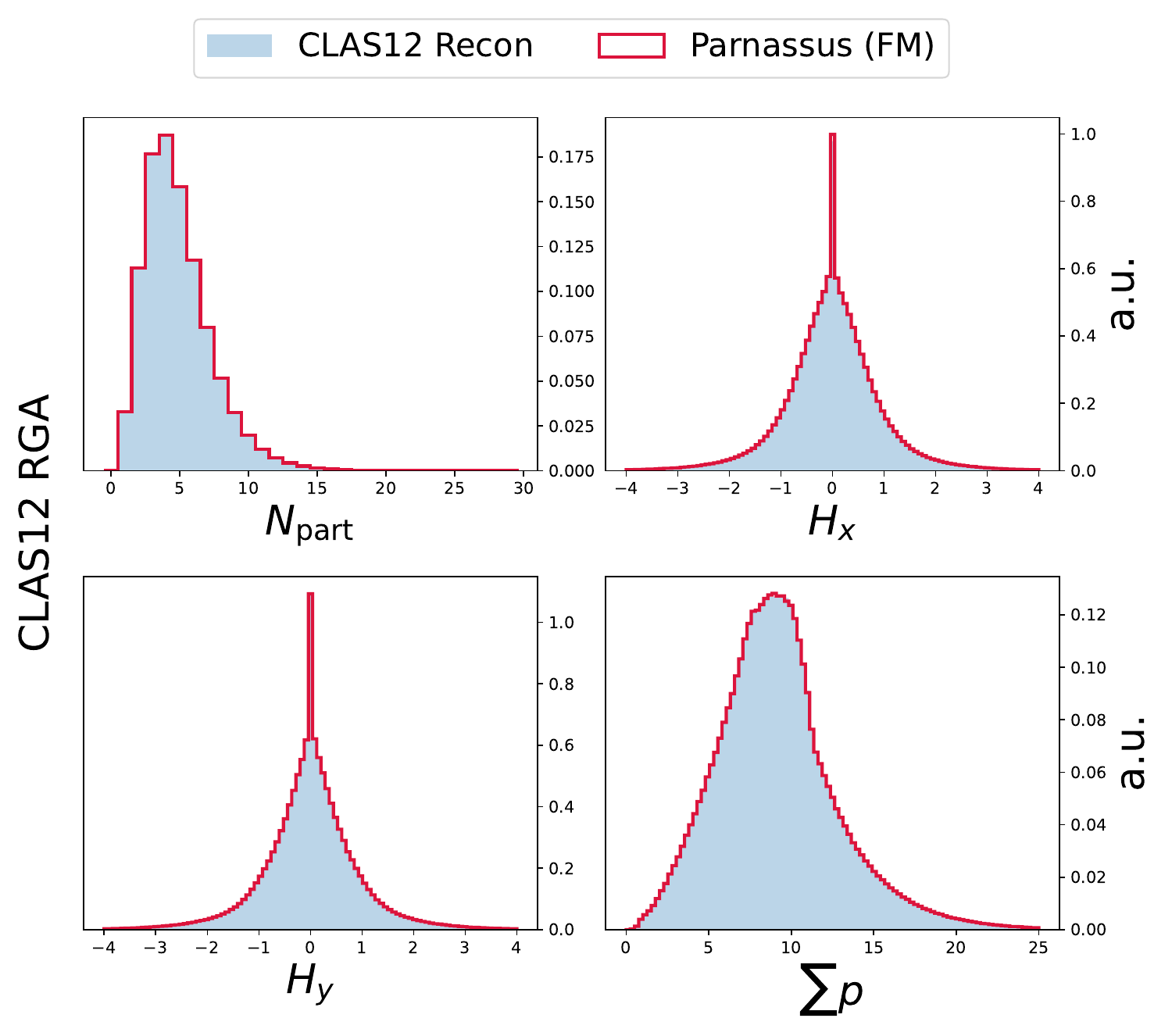}
    \caption{Event level fast simulation vs full simulation comparison}
    \label{fig:results_event}
\end{figure}

\begin{figure}
    \centering
    \includegraphics[width=\linewidth]{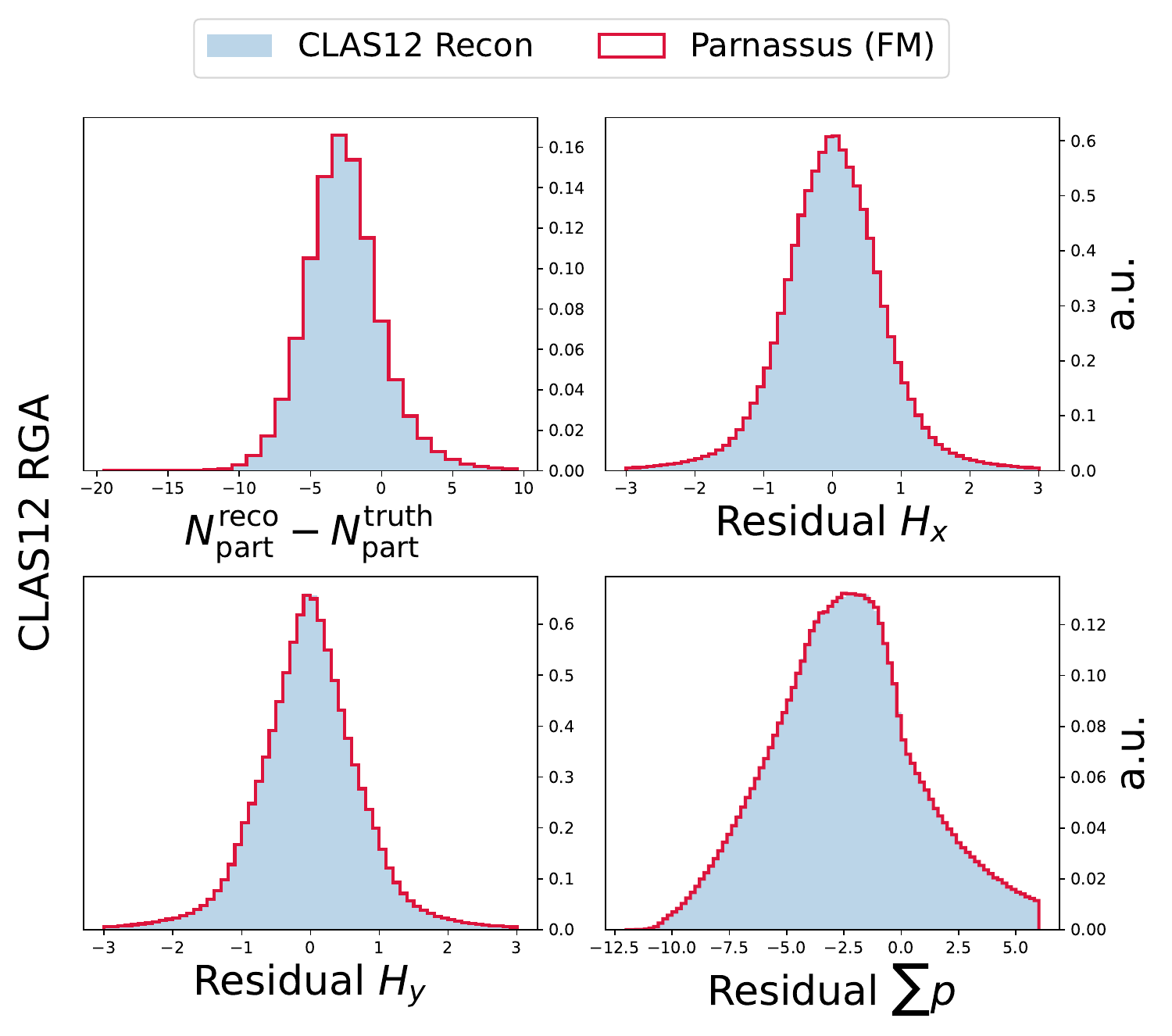}
    \caption{Residuals (reconstructed - truth) for event level fast simulation vs full simulation comparison}
    \label{fig:results_event_res}
\end{figure}

Figures \ref{fig:results_event} and \ref{fig:results_event_res} demonstrate accurate modeling of the full simulation on the event level. This includes high accuracy of the event level multiplicity prediction, which proved crucial for the CLAS12 PID predictions. This is an improvement from the slight inaccuracies in the multiplicity and multiplicity residual prediction mentioned in the CMS Parnassus paper \cite{Dreyer:2025zhp}. 

\begin{figure}
    \centering
    \includegraphics[width=\linewidth]{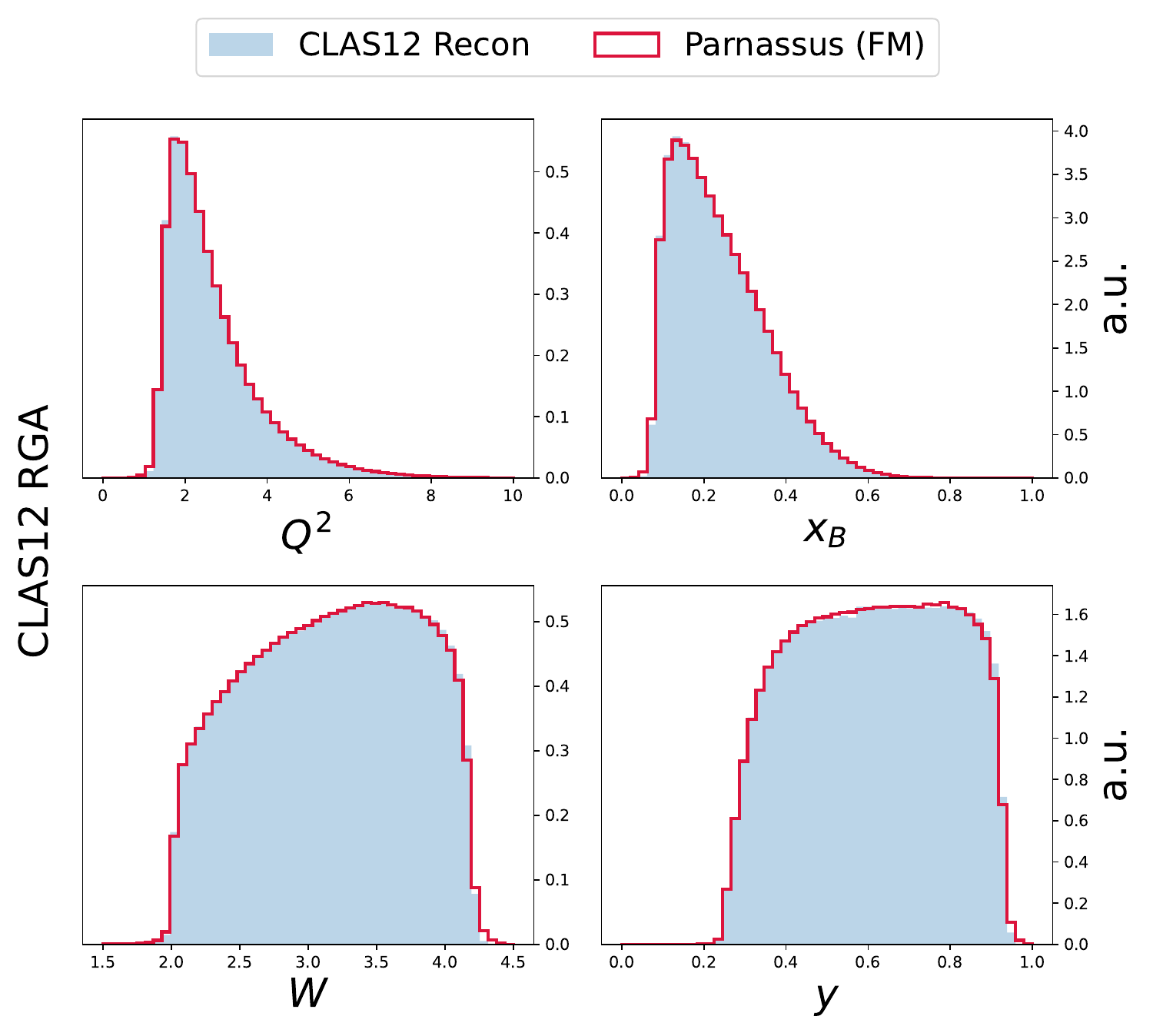}
    \caption{DIS variable fast simulation vs full simulation comparison}
    \label{fig:results_dis}
\end{figure}

\begin{figure}
    \centering
    \includegraphics[width=\linewidth]{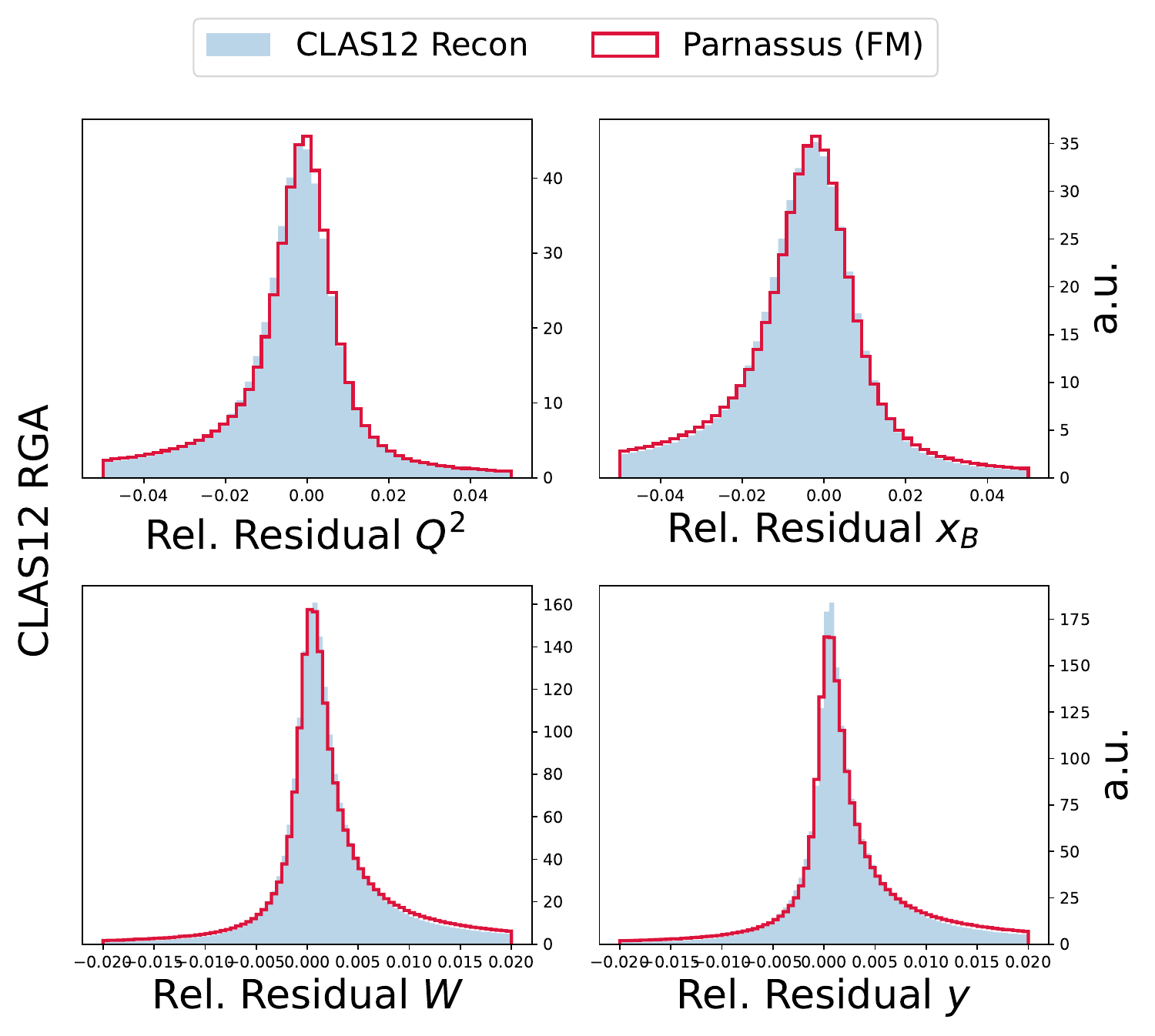}
    \caption{Relative residuals (reconstructed - truth) / truth for DIS variables fast simulation vs full simulation comparison.}
    \label{fig:results_dis_res}
\end{figure}

Since the DIS variables depend exclusively on the kinematics of the scattered electron, Figures \ref{fig:results_dis} and \ref{fig:results_dis_res} isolate the performance of the scattered electron reconstruction modeling, proving the reliability of the fast simulation to reconstruct DIS specific variables.

\subsection{Particle Level performance} \label{sec:results_particle}
\begin{figure}
    \centering
    \includegraphics[width=\linewidth]{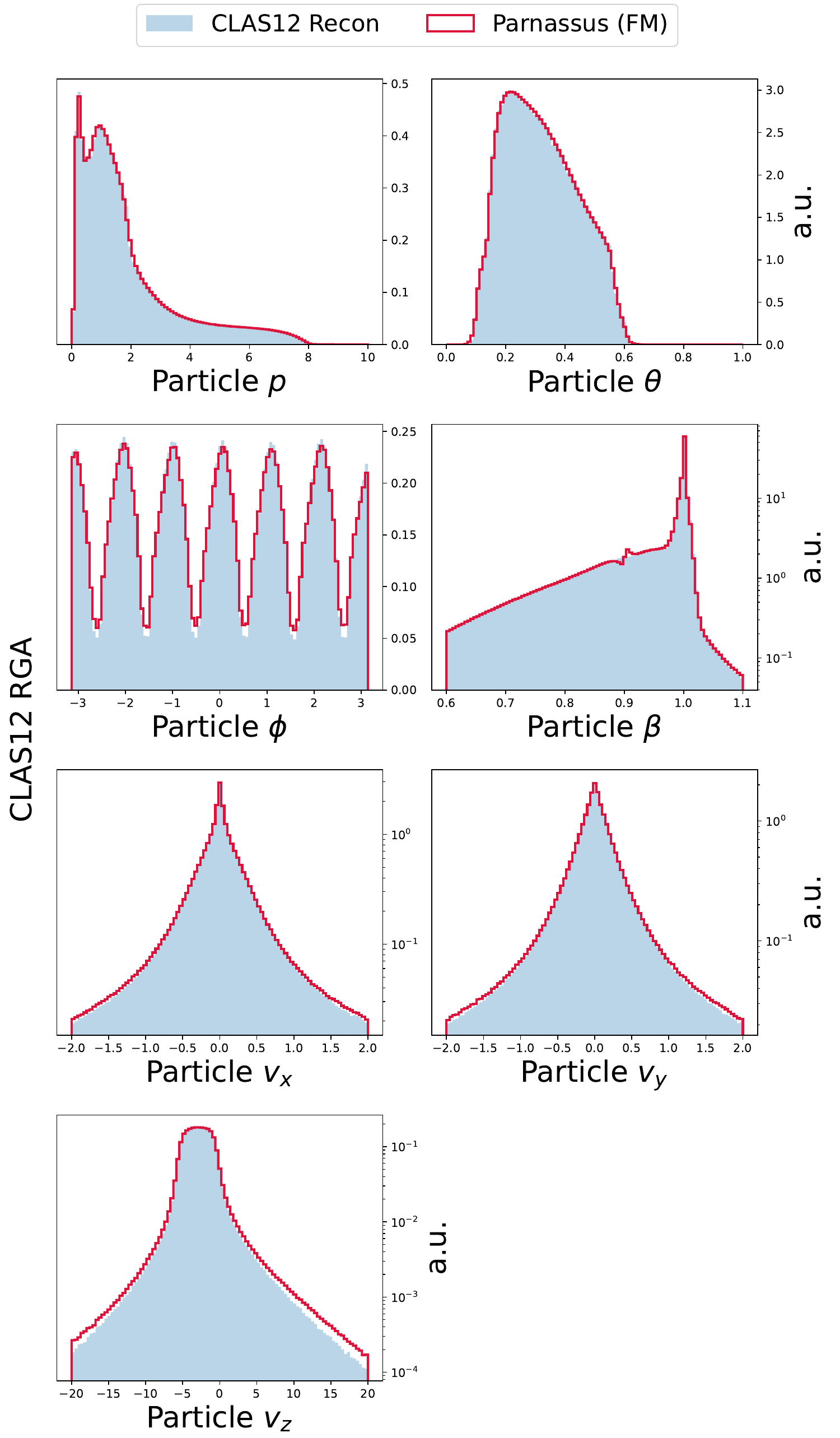}
    \caption{Particle level fast simulation vs full simulation comparison}
    \label{fig:results_particle}
\end{figure}

\begin{figure}
    \centering
    \includegraphics[width=\linewidth]{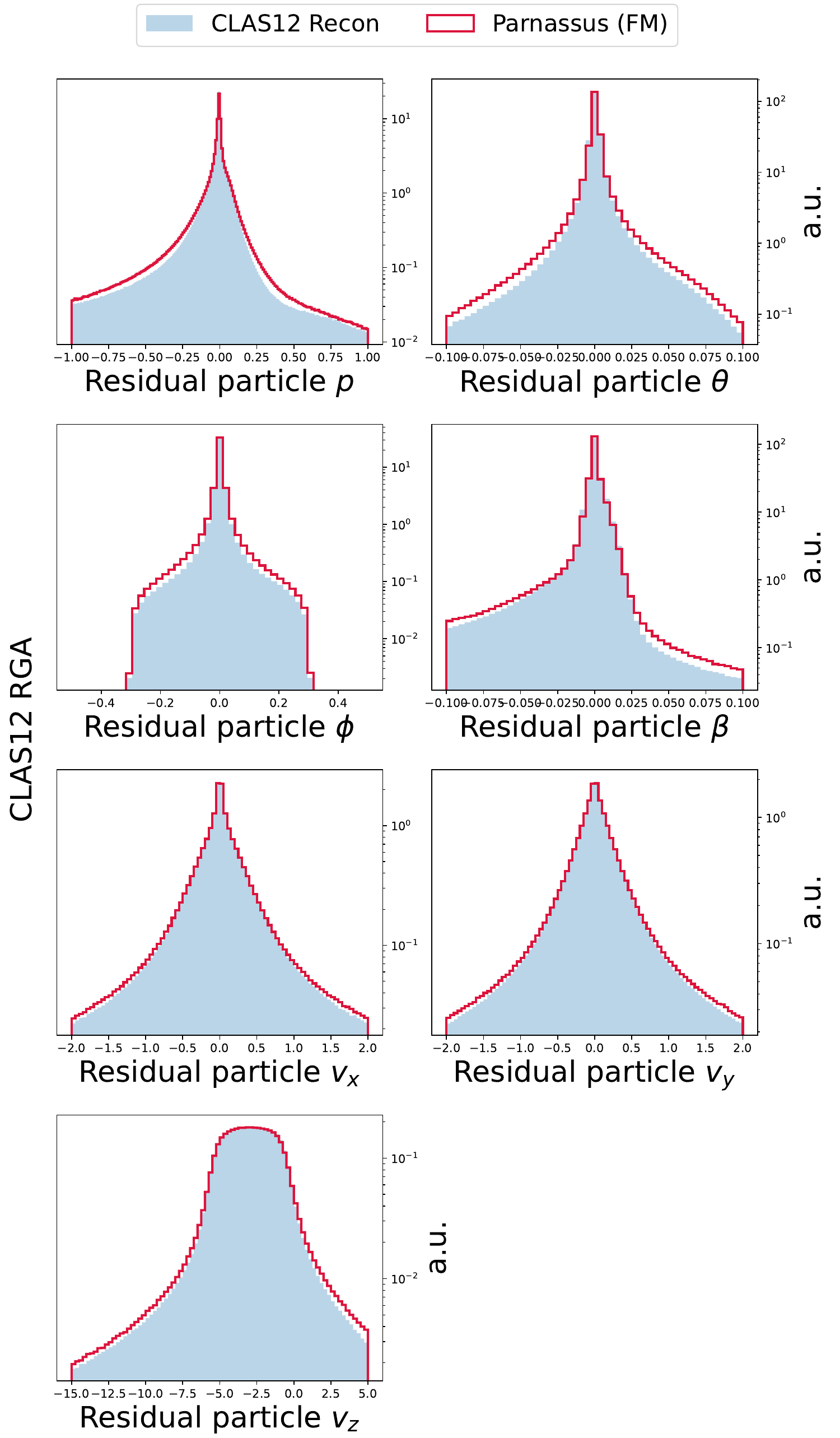}
    \caption{Residuals (reconstructed - truth) for particle level quantities fast simulation vs full simulation comparison}
    \label{fig:results_particle_res}
\end{figure}

The following histograms in this sections show the particle level performance of the Parnassus Fast simulation compared to the CLAS12 Full Simulation. Fig \ref{fig:results_particle} and \ref{fig:results_particle_res} show accurate modeling of the particle level quantities and their corresponding residuals. The residuals are calculated after particle matching with the Hungarian algorithm~\cite{HUNGARIAN}, which finds the best combination of matches between the generator and reconstruction level particles that minimizes the $dR = \sqrt{d\phi^2 + d\eta^2}$ of each particle. Any particle with $dR > 0.3$ is not included in the matching algorithm.

Here, a slight inaccuracy can be seen in the fast simulation's ability to replicate the particle resolutions for $p$, $\theta$, and $\phi$. The extent of this inaccuracy in the context of a comparison to data is explored in Sec~\ref{sec:results_dihadron}, but this over-smearing is a characteristic error of generative normalizing flow models.

\begin{figure*}
    \centering
    \includegraphics[width=0.9\textwidth]{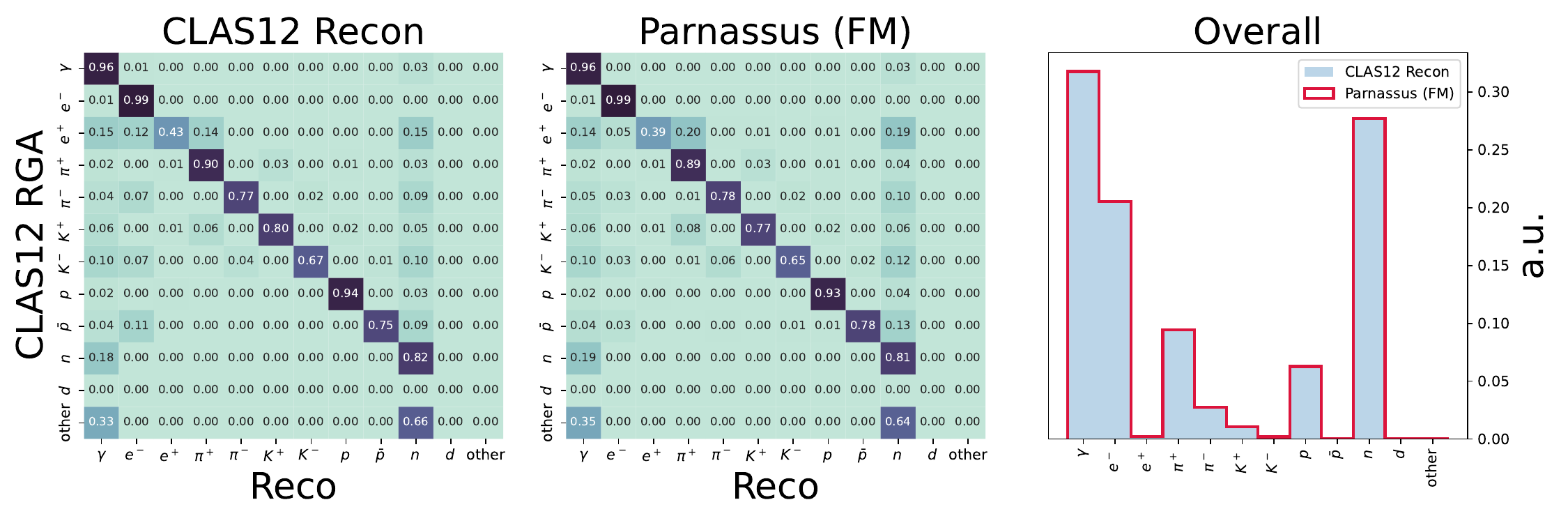}
    \caption{Particle identification fast simulation vs full simulation comparison}
    \label{fig:results_pdgId}
\end{figure*}

Furthermore, this work's unique addition of the finer Particle Identification reconstruction has succeeded. Fig \ref{fig:results_pdgId} demonstrates how accurately the model predicts the total yield per particle PID (far right plot), as well as how well each particle mis-ID rate is predicted (left two plots). These confusion matrix plots show the same non-diagonal structure for the full simulation and the fast simulation, showing that the particle identification of the fast simulation accurately predicts specific particle level identifications for matched particles. 

\subsection{Di-hadron Performance} \label{sec:results_dihadron}

\begin{figure*}
    \centering
    \includegraphics[width=0.9\textwidth]{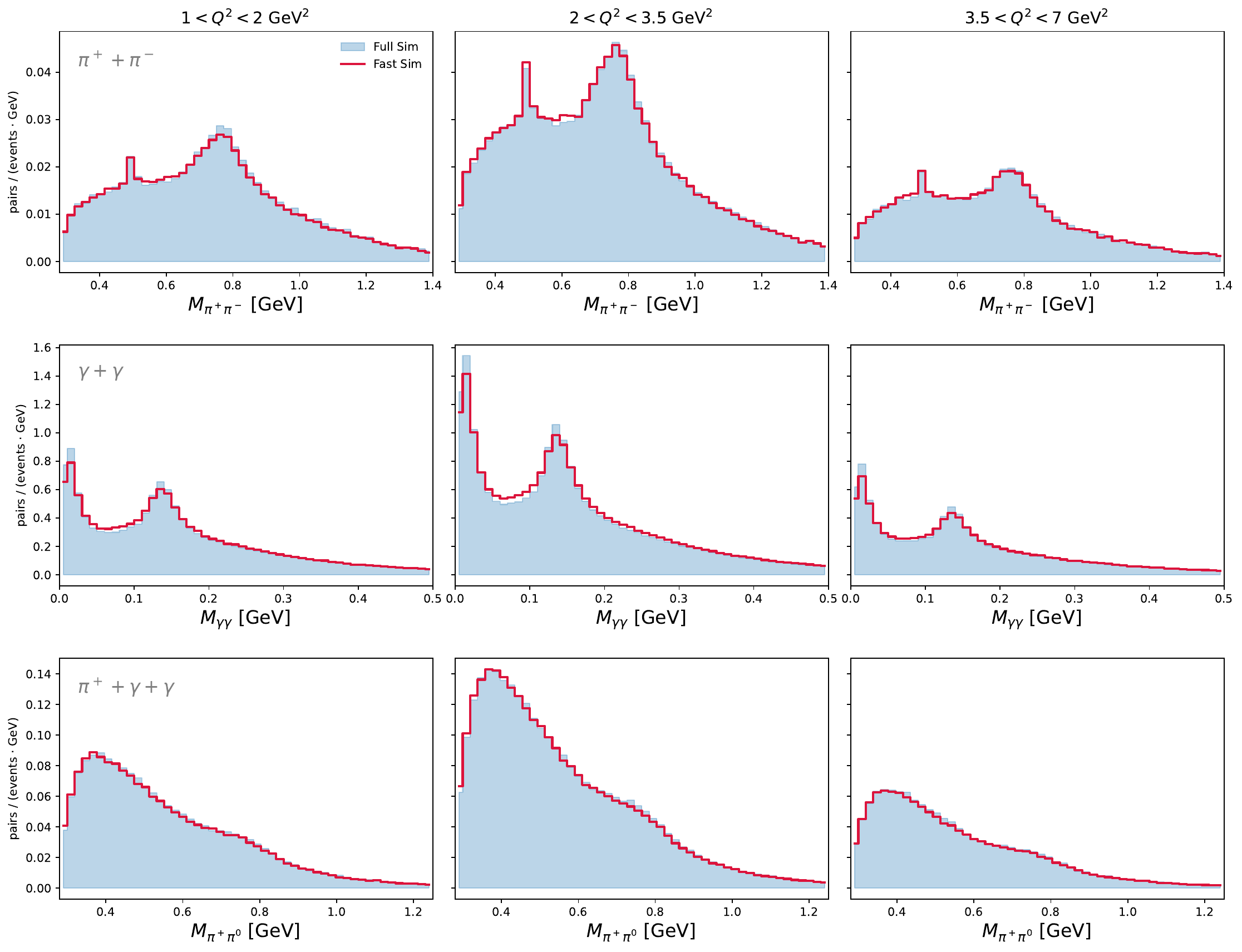}
    \caption{Invariant mass distributions of $\pi^+\pi^-$ (top), $\gamma \gamma$ (middle), and  $\pi^+\pi^0 (\gamma \gamma)$ (bottom) pairs shown in bins of $Q^2$. The $\pi^+\pi^0$ pairs have a cut on the di-photon mass around $(0.1,0.17)$ GeV to isolate the $\pi^0$. All plots shown have DIS regime cuts applied: $Q^2 > 1$ GeV, $W> 2$ GeV, $y < 0.8$, and $0.1 < z < 1$}
    \label{fig:mass_Q2_bins_grid}
\end{figure*}

In order to further test the performance of the fast simulation model, Fig \ref{fig:mass_Q2_bins_grid} compares the full and fast simulation invariant mass distributions of multi-particle states. The top row of Fig~\ref{fig:mass_Q2_bins_grid} shows the invariant mass of $\pi^+\pi^-$ pairs. Pairs are formed by taking every possible pion pair in each event and adding the four momenta together. The peak evident around $M\approx780$ MeV is the peak of the $\rho^0$ meson. Additionally, the visibility of the $K^0_S$ resonance peak around 500 MeV demonstrates the ability of Parnassus to model both narrow and broad resonance peaks. This agreement shown in the first row of Fig~\ref{fig:mass_Q2_bins_grid} demonstrates the fast simulation's ability to match the full simulation's correlations and per-event yield in reconstructing charged pions. Furthermore, the accuracy across bins in  $Q^2$ shows that the correlation between these reconstructed pairs and the scattered electron of their corresponding event is accurately modeled.

The second row in Fig~\ref{fig:mass_Q2_bins_grid} shows reconstructed di-photon pairs in the event. These pairs are found in the same manner as the pion pairs in the first row, and the peak around $M\approx134$ MeV correspond to the $\pi^0$ meson. This further demonstrates the ability of Parnassus to reconstruct multi-particle states, but more importantly shows that the model is able to capture the calorimeter clustering reconstruction artifact mentioned in Sec~\ref{sec:methods}. As discussed in \cite{matousek2025aiassistedobjectcondensationclustering}, there is a known CLAS12 behavior that produces false neutral clusters in the electromagnetic calorimeter. Some of these false neutrals get  mis-identified as low $E$ photons that produce a sharp peak at low invariant masses. This peak is modeled by Parnassus, demonstrating that this behavior of the detector simulation and reconstruction is properly predicted by the model.

The third row in Fig~\ref{fig:mass_Q2_bins_grid} shows the $\pi^+\pi^0$ invariant mass distribution. By pairing $\gamma \gamma$ pairs with positive pions and making a cut on the $\pi^0$ mass ($0.1 < M_{\gamma \gamma} < 0.17$), we can see how well the fast simulation models three particle correlations. The slight peak at the $\rho$ mass corresponds to the charged $\rho^+$ meson, which occurs in exclusive reactions. The $Q^2$ dependence of these three particle correlations are also accurately predicted by Parnassus. 

\begin{figure*}[!tp]
    \centering
    \includegraphics[width=0.9\textwidth]{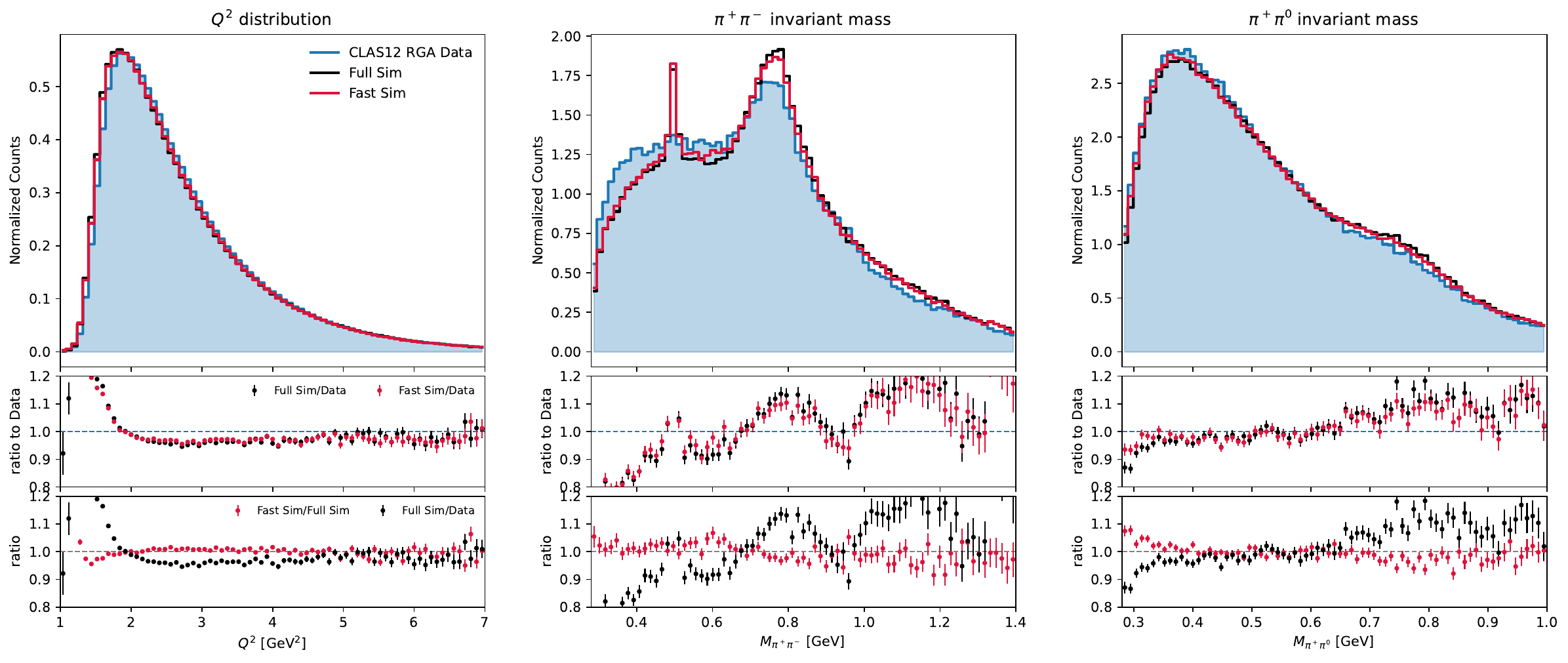}
    \caption{Comparison of the $Q^2$, $\pi^+\pi^-$, and $\pi^+,\pi^0$ distributions shown for the Parnassus Fast Simulation, the CLAS12 Full Simulation, and the CLAS12 RGA experimental data. The data is from the CLAS12 RGA Fall 2018 Inbending dataset, which corresponds to the synthetic dataset used in this work. The bottom-most panel shows the ratio of the fast sim and the full sim compared to the ratio of the full sim and the data. This quantifiably compares the inaccuracy of the fast sim in replicating the full sim to the inaccuracy of the full sim in replicating the data.}
    \label{fig:combined_data_comp}
\end{figure*}

Furthermore, Fig~\ref{fig:combined_data_comp} compares the $Q^2$, $\pi^+\pi^-$, and $\pi^+\pi^0$ invariant mass distributions for the normalized fast simulation, full simulation, and experimental data. The experimental data used here is from the Fall 2018 RGA Inbending pass 2 dataset, and is comparable to the clasdis synthetic dataset used in this work. This figure demonstrates that in each of these contexts, the differences between fast simulation and full simulation are small compared to the difference between full simulation and experimental data. The difference between the fast simulation and full simulation will have little to no impact on a comparison of simulation to data. Overall, this demonstrates the relevance of Parnassus in these contexts. Parnassus accurately matches the CLAS12 full simulation on the level of di-hadron pairs.

\section{Conclusions} \label{sec:conclusion}
This work provides the first full event fast detector and reconstruction simulation for CLAS12. This Flow Matching, set-to-set approach proves robust at accurately modeling the full detector simulation and reconstruction pipeline. It faithfully reproduces event and particle level histograms (Sec \ref{sec:results_event} and \ref{sec:results_particle}), and it maintains multi-particle correlations across the event (Sec \ref{sec:results_dihadron}). The comparison to experimental data in Fig~\ref{fig:combined_data_comp} demonstrates that the size of the inaccuracies between the model's prediction and the full simulation output are smaller or of comparable size to the inaccuracies between the full simulation and the data. 

We have built upon the previous Parnassus models by adding a pre-event filter (Sec \ref{sec:methods_filter}) and implementing a fine-grained Particle Identification prediction. This work demonstrates the flexibility of Parnassus to be able to perform well in the new context of medium energy, stationary target, precision experiments. Adaptations were made to not only accommodate the higher degree of flexibility required for a finer PID binning, but also to improve the particle multiplicity accuracy.

Future work could include further optimizing for speed or widening the scope of the model for use with the Forward Tagger or Central Detector. Work could also be done applying Parnassus to other experimental detector setups at CLAS12 or exploring how well this model performs on similar setups like the RGB experiment at CLAS12.

The Parnassus Fast simulation is now available for the CLAS12 RGA inbending experiment at Jefferson Lab. By providing high fidelity replications of the full simulation pipeline at evaluation speeds 2,800 times faster, this work helps alleviate the computational bottleneck of detector simulation and reconstruction at CLAS12 and represents a step toward opening the way for new simulation based analysis techniques.

\section*{DATA AND CODE AVAILABILITY}

The code used for data pre-processing, model training, inference, and figure production is available at \url{https://github.com/omphalos-mc/parnassus-clas12}. Pre-trained model checkpoints can also be found in this repository.quot

\section*{ACKNOWLEDGMENTS}

We thank the CLAS12 Collaboration for the use of the full simulation dataset. TH also thanks Ya-Feng Lo, Runze Li, and Chang Cheng for interesting discussions. This work was supported in part by the U.S. Department of Energy (DOE) under Contract No. DE-AC02-76SF00515 and Award No. DE-SC0009937, as well as Grant No. DE-SC0024505 and U.S. National Science Foundation Grant No. OAC-2417682. TH is supported by an MCGen Fellowship, under NSF Award OAC-2417682. DK is supported by the Minerva Grant No. 7015027, the Knell Family Institute for Artificial Intelligence, the Benoziyo Center for High Energy Physics, a BSF Grant No. 2024220, and the Krenter-Perinot Center for High Energy Particle Physics. This research used resources of the National Energy Research Scientific Computing Center (NERSC), a DOE Office of Science User Facility supported by the Office of Science of the U.S. Department of Energy under Contract No. DE-AC02-05CH11231, under NERSC award HEP-ERCAP0035546.

We acknowledge the use of Claude Code (Anthropic) throughout this project: for assistance in scripting and running the ablation studies, for brainstorming strategies to improve and develop the work, and for posing critiques of the paper draft. We take full responsibility for the content of this manuscript.

\appendix
\section{Data Preparation}
\label{app:A}
This Appendix lists and describes the cuts made to the training and test dataset in detail. Many of these cuts come from the common for CLAS12 Run Group A Analysis note \cite{avakian_clas12_nodate} and a supporting document for the pass 2 version of the data \cite{diehl_fiducial_nodate}.

The specific dataset used was the pre-processed clasdis Monte Carlo with the RGA Fall 2018 run conditions, inbending torus magnet polarity, and pass 2 reconstruction.

The cuts below were chosen because they cut on variables that are not predicted by Parnassus, so will not be accessible from the Parnassus output. Such variables include calorimeter energy deposition and hit positions, drift chamber trajectory coordinates, and PID confidence metrics ($\chi^2$ PID). 

The Sampling Fraction Cut is used to eliminate minimum ionizing particles (MIPs) from the electron sample because in the CLAS12 kinematic regime electrons are not MIPs and pions are. The Drift Chamber cuts eliminate the regions of the detector around the edges with low efficiencies. The PCAL Calorimeter cuts eliminate hits in the calorimeter that are at the edge and therefore have a high likelihood of not containing the full shower. The $\chi^2$ PID metric is calculated based on the timing information provided for charged hadrons and the mass hypothesis provided by the PID label.

\noindent\textbf{Electron Cuts:}
\begin{itemize}[nosep, topsep=4pt]
    \item Sampling Fraction Cut with Diagonal Cut as parameterized in \cite{diehl_fiducial_nodate}
    \item Drift Chamber "edge" Fiducial Cuts \cite{diehl_fiducial_nodate}
    \item "loose" PCAL Calorimeter Fiducial Cuts $9 < lu,lw, lv$ \cite{diehl_fiducial_nodate}
\end{itemize}

\noindent\textbf{Charged Hadron Cuts:}
\begin{itemize}[nosep, topsep=4pt]
    \item Drift Chamber "edge" Fiducial Cuts \cite{diehl_fiducial_nodate}
    \item $\chi^2$ PID Cut ("standard" for pions, $3\sigma$ for other hadrons) \cite{avakian_clas12_nodate}
\end{itemize}

\noindent\textbf{Photon Cuts:}
\begin{itemize}[nosep, topsep=4pt]
    \item "medium" PCAL Calorimeter Fiducial Cuts $14 < lu,lw, lv$ \cite{diehl_fiducial_nodate}
\end{itemize}

The Outlier Cuts below were chosen to eliminate outliers or improve the predictive accuracy of Parnassus. The first two cuts are discussed above in Sec~\ref{sec:methods_data}. These cut away particles not reconstructed in the Forward Detector, and events where no electron is reconstructed. They simplify the reconstruction task of Parnassus and improve accuracy and efficiency. The rest of the cuts in this list are designed to eliminate outliers in the data. For example, the $p < 10.6$ GeV cut removes particles with a reconstructed momentum greater than the energy of the beam. This is clearly nonphysical, and the inclusion of such particles during training skews the input feature space and harms the accuracy of the model. The vertex cuts are considerably looser than cuts that would often be made as part of the particle identification refinement to allow more flexibility with how these cuts are chosen downstream of the Parnassus model. They were chosen by tracking the mis-ID rate for different values of the cut and choosing a cut where the mis-ID rate plateaus. This plateau means the cut has minimal impact on the data, but still removes extreme outliers that would affect the feature space. The vertex cuts together remove 0.6\% of the data. The maximum $p$ cut removes 0.2\% of the data. The more impactful cut is the $\beta$ cut for photons. This is primarily because there is a sharp peak of photons with $\beta=0$ that is removed from this cut. Because of the calorimeter clustering artifact of the CLAS12 reconstruction chain, many fake photons with no timing information are identified by the Event Builder and assigned $\beta=0$. A standard cut for photon identification in many CLAS12 analysis is $0.9 < \beta < 1.1$. The cut is loosened here to allow future flexibility, but not loosened enough to include photons with no timing information.

\noindent\textbf{Outlier Cuts}
\begin{itemize}
    \item Only particles in FD $(5 < \theta^\circ < 35^\circ)$
    \item Only particles with a reconstructed $e^-$ (only in training dataset)
    \item No unidentified particles in reconstruction (PID=0)
    \item No undetectable particles in truth (neutrinos or muons)
    \item $p < 10.6$ GeV
    \item $-40cm < v_z < 30cm$
    \item $\sqrt{v_x^2 + v_y^2} < 20cm$
    \item for electrons and photons: $0 < \beta < 2$
\end{itemize}

\clearpage
\bibliographystyle{cms_unsrt}
\bibliography{references}

\end{document}